# Endogenous measurement compatibility in a zero-sum CHSH game

*Dripto Bakshi*

*Indian Institute of Technology Kharagpur*

*Email: dripto@hss.iitkgp.ac.in*

**Abstract**

*We study a zero-sum variant of the CHSH game in which two players sharing a maximally entangled state independently determine the distributions of their opponent’s inputs. When measurement observables are fixed at the cooperative Tsirelson settings, the expected payoff equals* $\frac{1}{\sqrt{2}}$ *for every input distribution. When the players independently select planar binary projective observables and their measurement commitments are publicly observed before input distributions are selected, the resulting game admits a mixed-strategy equilibrium with value zero. Neither player can employ a deterministic measurement profile in equilibrium. More importantly, in every equilibrium, each player’s two measurement observables coincide up to an outcome relabelling almost surely. Consequently, equilibrium measurement configurations satisfy the classical CHSH inequality despite the availability of maximal entanglement. Strategic control over measurement commitments and subsequent input selection endogenously eliminates measurement incompatibility.*

**Keywords:** CHSH game; Tsirelson bound; nonlocal games; quantum game theory; endogenous information; Nash equilibrium; Bell state; measurement coordination

# 1. Introduction

Bell’s theorem rules out local hidden-variable accounts of quantum correlations [Bell 1964]. The Clauser–Horne–Shimony–Holt (CHSH) inequality is the experimentally relevant form of that constraint [Clauser–Horne–Shimony–Holt 1969]. Two parties receive bits $x, y \in \{0, 1\}$, return bits $a, b \in \{0, 1\}$, and succeed when $a \oplus b = xy$. Under uniformly and independently distributed inputs, no local classical strategy wins with probability greater than $3/4$. Shared entanglement raises the winning probability to $\cos^2(\pi/8) = \frac{1+1/\sqrt{2}}{2}$, and Tsirelson’s bound states that no quantum strategy can do better under this input distribution (Tsirelson 1980). In the language of computer science, the same protocol is the canonical two-player XOR nonlocal game [Cleve–Høyer–Toner–Watrous 2004]: a referee samples the inputs and scores a cooperative team. The quantum advantage is therefore a *team* advantage. It requires a shared Bell pair and a matched four-tuple of local observables.

A separate literature treats the two laboratories as players in the game-theoretic sense. The quantization programme of Meyer and of Eisert, Wilkens and Lewenstein replaces classical mixed strategies by local unitaries acting on an entangled state [Meyer 1999; Eisert–Wilkens–Lewenstein 1999]. That construction has been criticised on the ground that the resulting “quantum equilibrium” is typically an equilibrium of an enlarged classical game, not a new solution of the original rules [van Enk–Pike 2002; Benjamin–Hayden 2001]. The present paper does not quantize Prisoner’s Dilemma. It keeps the CHSH scoring rule and asks a narrower question: which ingredients of the standard CHSH protocol can be transferred to self-interested players without destroying Tsirelson’s number?

The standard protocol assigns two distinct tasks to the referee. The referee draws the query bits, and the referee (or an equivalent protocol designer) commits both laboratories to a coordinated choice of instruments. Those tasks need not travel together. One may eliminate the query lottery and allow each player to choose the law of the bit they send, while a designer still loads the cooperative Tsirelson bases. One may, in addition, allow each laboratory to choose its own pair of instruments. The two modifications are not equivalent. Distinguishing them is the purpose of this note.

The distribution-independence of the Tsirelson correlators is already visible in the worst-case analysis of nonlocal games [Ambainis et al. 2013]. Conflicting-interest nonlocal games have likewise been studied [Pappa et al. 2015; Lawson, Linden & Popescu 2010]. The present work differs in combining three features that do not appear together in that literature: strictly zero-sum payoffs, public observability of the measurement commitments before the query stage, and endogenous control by each player of the opponent’s input distribution. This combination produces an endogenous collapse of measurement incompatibility that is absent from the earlier models. Wolf, Pérez-García and Fernández (2009) establish a close connection between the joint measurability of quantum observables and the possibility of violating a Bell inequality; the present analysis shows that strategic incentives can eliminate that incompatibility in equilibrium.

Section 2 records the classical baseline. If the players are zero-sum, control their own query laws, and choose deterministic response maps, a sign-flip symmetry forces expected payoff zero (winning probability $\frac{1}{2}$). Already in the classical theory, removing the referee and opposing the two laboratories destroys the cooperative value $3/4$. That fact is not offered as a contribution; it supplies the zero against which the quantum statements are compared.

Section 3 studies two quantum extensive forms on the single state $|\Phi^+\rangle$. In Scenario I the instruments are frozen at the cooperative Tsirelson settings and only the query laws $(p, q)$ are strategic. The four quantities $V(x, y) = P(a = b \mid xy) - P(a \neq b \mid xy)$ then equal $(c, c, c, -c)$ with $c = \frac{1}{\sqrt{2}}$, so Bob’s payoff equals $c$ for every $(p, q)$ (Lemma 2). Endogenous signals alone do not affect Tsirelson’s number. In Scenario II the instruments are also strategic. Alice chooses a pair of measurement angles $(\phi_0, \phi_1)$, Bob chooses $(\theta_0, \theta_1)$, and both then choose query laws. A one-sided relabelling of outputs flips the sign of every $V(x, y)$ on $|\Phi^+\rangle$ and therefore flips the payoff. Mixing a measurement map with its relabelling holds the opponent at payoff zero. Both players possess such a mix, so the mixed-strategy value is zero and every Nash equilibrium pays zero (Lemma 3). The Bell pair remains available; equilibrium play does not extract it.

Cooperative CHSH, the payoff of Scenario I, and Nash play of Scenario II are therefore three different numbers $\left(\frac{1}{\sqrt{2}},\ \frac{1}{\sqrt{2}},\ 0\right)$. The first two coincide when the instruments are designed. The third appears as soon as each laboratory chooses its own bases. Nonlocality in the CHSH game is a cooperative technology. Entanglement without a coordinated assignment of instruments is inert against a zero-sum opponent.

The observation is limited, and once it is stated it is elementary. It is nevertheless easy to miss, because “quantum CHSH” is often treated as a single object. Device-independent protocols and the complexity theory of XOR games continue to rely on a designer or referee who fixes or recommends the measurements; the present note does not address those settings. It isolates the coordination assumption on which they rest. If that assumption is granted, Lemma 2 states that adversarial query frequencies are harmless. If it is withdrawn, Lemma 3 states that the quantum advantage does not survive as equilibrium play.

Only $|\Phi^+\rangle$ is used. The remaining Bell states are local-Pauli images of $\Phi^+$ and reproduce both lemmas after a shift of angles. Averaging over a hidden Bell state is a different game, equivalent to play on $I/4$, and is not required here. The remainder of the paper is short. Section 2 treats the classical game. Section 3 treats Scenarios I and II. Section 4 concludes.

## 2. The Classical non-cooperative CHSH game

In the classical CHSH game, two players—Alice (the minimizer/saboteur) and Bob (the maximizer)—choose local deterministic output strategies. The referee’s inputs are bits $x \in \{0,1\}$ for Alice and $y \in \{0,1\}$ for Bob.

We endogenize the input distribution:

Alice chooses input $y = 1$ with probability $p \in [0,1]$and $y = 0$ with probability $1 - p$.

Bob chooses input $x = 1$ with probability $q \in [0,1]$and $x = 0$ with probability $1 - q$.

Thus, each player chooses the query bit that the other player will receive. In the classical benchmark, the players simultaneously and privately select their respective response maps and query probabilities. The selected response maps are binding and are implemented automatically following the realization of the inputs. The realization of a player’s randomization over response maps is not observed by the opponent before the selection of query probabilities.

As stated in the CHSH game, let’s say Bob’s response is given by $b(y) \in \{0,1\}$ and that of Alice is given by $a(x) \in \{0,1\}$. The set of pure strategies are given as follows:

*Alice’s pure strategies:* $\mathcal{S}_A = \{s_{A1}, s_{A2}, s_{A3}, s_{A4}\}$ are:

- $s_{A1}: a(0) = 0, a(1) = 0$
- $s_{A2}: a(0) = 0, a(1) = 1$
- $s_{A3}: a(0) = 1, a(1) = 0$
- $s_{A4}: a(0) = 1, a(1) = 1$

*Bob’s pure strategies:* $\mathcal{S}_B = \{s_{B1}, s_{B2}, s_{B3}, s_{B4}\}$are defined symmetrically:

- $s_{B1}: b(0) = 0, b(1) = 0$
- $s_{B2}: b(0) = 0, b(1) = 1$
- $s_{B3}: b(0) = 1, b(1) = 0$
- $s_{B4}: b(0) = 1, b(1) = 1$

*The Payoffs:*

For any $(x, y) \in \{0,1\}^2$, Bob’s payoff is given by $+1$if $a(x) \oplus b(y) = xy$ and $-1$ otherwise. Alice receives the negative of Bob’s payoff. Clearly, if $(x, y) \in \{(0,0), (0,1), (1,0)\}$ then $x.y = 0$ and thus, Bob’s payoff is $= 1$ iff $a(x) \oplus b(y) = 0$ i.e. $a(x) = b(y)$. If $(x, y) = (1,1)$ then Bob’s payoff is $= 1$ iff $a(x) \oplus b(y) = 1$ i.e. $a(x) \neq b(y)$.

Define $V(x,y) = (-1)^{a(x)+b(y)} \in \{-1,1\}$. Then, for a given $(x,y) \in \{0,1\}^2$, the payoff to Bob is $V(x,y)$ when $xy = 0$ and $-V(x,y)$ when $xy = 1$.

Thus, given the mixed strategies $(p, 1-p) and\ (q, 1-q)$ chosen by Alice & Bob respectively, Bob’s payoff is given by

$$\Pi_B(p,q) = (1-q)(1-p)V(0,0) + q(1-p)V(1,0) + (1-q)pV(0,1) - qpV(1,1)$$

The corresponding winning probability of Bob is $\frac{1+\Pi_B(p,q)}{2}$. Alice’s payoff is $\Pi_A = -\Pi_B$.

The payoffs $\Pi_B(p,q)$, for each of the 16 combinations of pure strategies $(s_{Ai}, s_{Bj})$ are listed in the payoff matrix $M(p,q)$, where rows correspond to Alice’s strategies and columns to Bob’s:

| Alice \ Bob | $\boldsymbol{s_{B1}}$ | $\boldsymbol{s_{B2}}$ | $\boldsymbol{s_{B3}}$ | $\boldsymbol{s_{B4}}$ |
| --- | --- | --- | --- | --- |
| $\boldsymbol{s_{A1}}$ | $1-2qp$ | $1-2p+2pq$ | $-1+2p-2pq$ | $-1+2qp$ |
| $\boldsymbol{s_{A2}}$ | $1-2q+2pq$ | $1-2p-2q+2qp$ | $-1+2p+2q-2qp$ | $-1+2q-2pq$ |
| $\boldsymbol{s_{A3}}$ | $-1+2q-2pq$ | $-1+2p+2q-2qp$ | $1-2p-2q+2qp$ | $1-2q+2pq$ |
| $\boldsymbol{s_{A4}}$ | $-1+2qp$ | $-1+2p-2pq$ | $1-2p+2pq$ | $1-2qp$ |

Each entry is Bob’s expected payoff when Alice plays the corresponding row pure strategy and Bob plays the column pure strategy.

***Lemma 1:***

*In any mixed strategy Nash equilibrium,* $\Pi_B^* = 0$ *i.e.* $p_{B,w}^* = \frac{1}{2}$ *.*

*Proof:*

Let Bob play a mixed strategy $\vec{\mu} = (\mu_1, \mu_2, \mu_3, \mu_4)^T$ with $\sum \mu_i = 1, \mu_i \geq 0$. Given Bob’s mixed strategy, let us denote the expected value accruing to Alice if she plays a pure strategy $s_{Aj}$ is given by $E_{s_{Aj}}(\Pi_{\mathrm{A}})\ \forall\, j \in \{1,2,3,4\}$. Clearly,

$$E_{s_{A1}}(\Pi_{\mathrm{A}}) = -[\mu_1(1-2qp) + \mu_2(1-2p+2pq) + \mu_3(-1+2p-2pq) + \mu_4(-1+2qp)] \quad (1)$$

$$E_{s_{A2}}(\Pi_{\mathrm{A}}) = -[\mu_1(1-2q+2pq) + \mu_2(1-2p-2q+2qp) + \mu_3(-1+2p+2q-2qp) + \mu_4(-1+2q-2pq)] \quad (2)$$

$$E_{s_{A3}}(\Pi_{\mathrm{A}}) = -[\mu_1(-1+2q-2qp) + \mu_2(-1+2p+2q-2qp) + \mu_3(1-2p-2q+2qp) + \mu_4(1-2q+2qp)] \quad (3)$$

$$E_{s_{A4}}(\Pi_{\mathrm{A}}) = -[\mu_1(-1+2qp) + \mu_2(-1+2p-2pq) + \mu_3(1-2p+2pq) + \mu_4(1-2qp)] \quad (4)$$

If Bob plays a mixed strategy $\vec{\mu} \in \left\{\left(\frac{1}{2},0,0,\frac{1}{2}\right), \left(0,\frac{1}{2},\frac{1}{2},0\right)\right\}$, then $E_{s_{Aj}}(\Pi_{\mathrm{A}}) = 0\ \forall\, j \in \{1,2,3,4\}$.

i.e. $\Pi_{\mathrm{A}} = 0$ necessarily, irrespective of Alice’s strategy and $(p,q)$. Hence, in the Nash equilibrium, $\Pi_{\mathrm{B}} \geq 0$ necessarily.

Let Alice play a mixed strategy $\vec{\theta} = (\theta_1, \theta_2, \theta_3, \theta_4)^T$ with $\sum \theta_i = 1, \theta_i \geq 0$. Given Alice’s mixed strategy, let us denote the expected value accruing to Bob if he plays a pure strategy $s_{Bj}$ is given by $E_{s_{Bj}}(\Pi_{\mathrm{B}}) \; \forall \, j \in \{1,2,3,4\}$. Clearly,

$$E_{s_{B1}}(\Pi_{\mathrm{B}}) = \theta_1(1 - 2qp) + \theta_2(1 - 2q + 2pq) + \theta_3(-1 + 2q - 2pq) + \theta_4(-1 + 2qp) \quad (5)$$

$$E_{s_{B2}}(\Pi_{\mathrm{B}}) = \theta_1(1 - 2p + 2pq) + \theta_2(1 - 2p - 2q + 2qp) + \theta_3(-1 + 2p + 2q - 2qp) + \theta_4(-1 + 2p - 2pq) \quad (6)$$

$$E_{s_{B3}}(\Pi_{\mathrm{B}}) = \theta_1(-1 + 2p - 2qp) + \theta_2(-1 + 2p + 2q - 2qp) + \theta_3(1 - 2p - 2q + 2qp) + \theta_4(1 - 2p + 2qp) \quad (7)$$

$$E_{s_{B4}}(\Pi_{\mathrm{B}}) = \theta_1(-1 + 2qp) + \theta_2(-1 + 2q - 2pq) + \theta_3(1 - 2q + 2pq) + \theta_4(1 - 2qp) \quad (8)$$

If Alice plays a mixed strategy $\vec{\theta} \in \left\{\left(\frac{1}{2}, 0, 0, \frac{1}{2}\right), \left(0, \frac{1}{2}, \frac{1}{2}, 0\right)\right\}$, then $E_{s_{Bj}}(\Pi_{\mathrm{B}}) = 0 \; \forall \, j \in \{1,2,3,4\}$.

i.e. $\Pi_{\mathrm{B}} = 0$ necessarily, irrespective of Bob’s strategy and $(p, q)$. Hence, in the Nash equilibrium, $\Pi_{\mathrm{A}} \geq 0$ i.e. $\Pi_{\mathrm{B}} \leq 0$ necessarily.

Thus, we can conclude that in the Nash equilibrium, $\Pi_{\mathrm{B}} = 0$ necessarily.

Let, Bob’s winning probability be = $p_{B,w}$.

Therefore, $(+1)p_{B,w} + (-1)(1 - p_{B,w}) = 0$ i.e. $p_{B,w} = \frac{1+0}{2} = \frac{1}{2}$.

Thus, in any mixed strategy Nash equilibrium Alice (and thereby Bob since it’s a zero - sum game) ends up getting an equilibrium payoff = 0 i.e. the winning probability is = ½ for each player in the Nash equilibrium. ■

## 3. The Quantum non-cooperative CHSH game

Bob and Alice have an initial entangled shared state $|\psi\rangle = |\Phi^+\rangle = \frac{1}{\sqrt{2}}(|00\rangle + |11\rangle)$ .The two players engage in a zero-sum game. Alice is the minimizer (saboteur). Bob is the maximizer (as in Section 2).

Bob sends Alice a bit $x \in \{0, 1\}$. Alice sends Bob a bit $y \in \{0, 1\}$. After receiving the other’s bit, Alice produces an output $a(x) \in \{0, 1\}$ and Bob produces $b(y) \in \{0, 1\}$. The CHSH winning event is $a(x) \oplus b(y) = xy$. For each realized pair $(x, y)$ in the classical game we defined $V(x, y) = (-1)^{a(x)+b(y)} \in \{-1,1\}$.

In the quantum version of the game, the expected value of $V(x, y)$ is given by

$$\hat{V}(x, y) = 1.\, P(\mathrm{a(x)} = b(y) \mid x, y) + (-1).\, P(\mathrm{a(x)} \neq b(y) \mid x, y) \in [-1,1].$$

Thus, given the mixed strategies $(p, 1 - p)$ *and* $(q, 1 - q)$ chosen by Alice & Bob respectively, Bob’s payoff is given by:

$$\Pi_B(p, q) = (1 - q)(1 - p)\hat{V}(0,0) + q(1 - p)\hat{V}(1,0) + (1 - q)p\hat{V}(0,1) - qp\hat{V}(1,1).$$

And $\Pi_A(p, q) = -\Pi_B(p, q)$. The players share $|\psi\rangle = |\Phi^+\rangle$ and cannot communicate after the signals are sent, except through those signals. Each output is the computational-basis outcome of a local projective measurement in a real $XZ$ frame.

A measurement strategy for Alice is a map from the bit she will receive to a basis, $\left(\gamma_A^{(0)}, \gamma_A^{(1)}\right)$. A measurement strategy for Bob is $\left(\gamma_B^{(0)}, \gamma_B^{(1)}\right)$. Let $\phi_x = 2\gamma_A^{(x)},\ \theta_y = 2\gamma_B^{(y)}$.

What this means is that Alice perceives

$|0\rangle = \begin{pmatrix} 1 \\ 0 \end{pmatrix}$ as $|0_{A^{(x)}}\rangle = \begin{pmatrix} cos\gamma_A^{(x)} \\ -sin\gamma_A^{(x)} \end{pmatrix}$ and $|1\rangle = \begin{pmatrix} 0 \\ 1 \end{pmatrix}$ as $|1_{A^{(x)}}\rangle = \begin{pmatrix} sin\gamma_A^{(x)} \\ cos\gamma_A^{(x)} \end{pmatrix}$.

Similarly, Bob perceives

$|0\rangle = \begin{pmatrix} 1 \\ 0 \end{pmatrix}$ as $|0_{B^{(y)}}\rangle = \begin{pmatrix} cos\gamma_B^{(y)} \\ -sin\gamma_B^{(y)} \end{pmatrix}$ and $|1\rangle = \begin{pmatrix} 0 \\ 1 \end{pmatrix}$ as $|1_{B^{(y)}}\rangle = \begin{pmatrix} sin\gamma_B^{(y)} \\ cos\gamma_B^{(y)} \end{pmatrix}$.

The transformed bases as per the basis angles chosen by Bob and Alice are given as follows.

$$|00\rangle = \begin{pmatrix} 1 \\ 0 \\ 0 \\ 0 \end{pmatrix} \rightarrow |0_{A^{(x)}}\rangle \otimes |0_{B^{(y)}}\rangle = \begin{pmatrix} cos\gamma_A^{(x)} cos\gamma_B^{(y)} \\ -cos\gamma_A^{(x)} sin\gamma_B^{(y)} \\ -sin\gamma_A^{(x)} cos\gamma_B^{(y)} \\ sin\gamma_A^{(x)} sin\gamma_B^{(y)} \end{pmatrix}$$

$$|01\rangle = \begin{pmatrix} 0 \\ 1 \\ 0 \\ 0 \end{pmatrix} \rightarrow |0_{A^{(x)}}\rangle \otimes |1_{B^{(y)}}\rangle = \begin{pmatrix} cos\gamma_A^{(x)} sin\gamma_B^{(y)} \\ cos\gamma_A^{(x)} cos\gamma_B^{(y)} \\ -sin\gamma_A^{(x)} sin\gamma_B^{(y)} \\ -sin\gamma_A^{(x)} cos\gamma_B^{(y)} \end{pmatrix}$$

$$|10\rangle = \begin{pmatrix} 0 \\ 0 \\ 1 \\ 0 \end{pmatrix} \rightarrow |1_{A^{(x)}}\rangle \otimes |0_{B^{(y)}}\rangle = \begin{pmatrix} sin\gamma_A^{(x)} cos\gamma_B^{(y)} \\ -sin\gamma_A^{(x)} sin\gamma_B^{(y)} \\ cos\gamma_A^{(x)} cos\gamma_B^{(y)} \\ -cos\gamma_A^{(x)} sin\gamma_B^{(y)} \end{pmatrix}$$

$$|11\rangle = \begin{pmatrix} 0 \\ 0 \\ 0 \\ 1 \end{pmatrix} \rightarrow |1_{A^{(x)}}\rangle \otimes |1_{B^{(y)}}\rangle = \begin{pmatrix} sin\gamma_A^{(x)} sin\gamma_B^{(y)} \\ sin\gamma_A^{(x)} cos\gamma_B^{(y)} \\ cos\gamma_A^{(x)} sin\gamma_B^{(y)} \\ cos\gamma_A^{(x)} cos\gamma_B^{(y)} \end{pmatrix}$$

Therefore, the final joint perceived states when the initial entangled state of the system is $|\Phi^+\rangle$ is given as follows:

$$|\Phi^+\rangle = \frac{1}{\sqrt{2}}(|00\rangle + |11\rangle) \rightarrow \frac{1}{\sqrt{2}}(|0_{A^{(x)}}\rangle \otimes |0_{B^{(y)}}\rangle + |1_{A^{(x)}}\rangle \otimes |1_{B^{(y)}}\rangle) = \frac{1}{\sqrt{2}}\begin{pmatrix} \cos\left(\gamma_B^{(y)} - \gamma_A^{(x)}\right) \\ \sin\left(\gamma_A^{(x)} - \gamma_B^{(y)}\right) \\ -\sin\left(\gamma_A^{(x)} - \gamma_B^{(y)}\right) \\ \cos\left(\gamma_B^{(y)} - \gamma_A^{(x)}\right) \end{pmatrix} = |FS_{(\Phi^+)}\rangle$$

If the rotated state is $\frac{1}{\sqrt{2}}\begin{pmatrix} \mathrm{a} \\ \mathrm{b} \\ c \\ \mathrm{d} \end{pmatrix}$ then $P_{00} = \frac{|a|^2}{2}$, $P_{01} = \frac{|b|^2}{2}$, $P_{10} = \frac{|c|^2}{2}$, $P_{11} = \frac{|d|^2}{2}$,
and $\hat{V} = (P_{00} + P_{11}) - (P_{01} + P_{10})$.

For $|\Phi^+\rangle$ the rotated perceived state is $\frac{1}{\sqrt{2}}\begin{pmatrix} \cos\left(\gamma_B^{(y)} - \gamma_A^{(x)}\right) \\ \sin\left(\gamma_A^{(x)} - \gamma_B^{(y)}\right) \\ -\sin\left(\gamma_A^{(x)} - \gamma_B^{(y)}\right) \\ \cos\left(\gamma_B^{(y)} - \gamma_A^{(x)}\right) \end{pmatrix}$.

Hence $P(\text{match}) = \cos^2\left(\gamma_B^{(y)} - \gamma_A^{(x)}\right)$ and $P(\text{mismatch}) = \sin^2\left(\gamma_B^{(y)} - \gamma_A^{(x)}\right)$, so

$\hat{V}(x, y) = \cos\left(2\left(\gamma_B^{(y)} - \gamma_A^{(x)}\right)\right) = \cos(\theta_y - \phi_x)$.

*Scenario I: frozen cooperative CHSH bases, endogenous signals*

A designer (or a protocol) fixes the cooperative Tsirelson instruments.

$\phi_0 = 0$, $\phi_1 = \frac{\pi}{2}$, $\theta_0 = \frac{\pi}{4}$, $\theta_1 = -\frac{\pi}{4}$ and these maps are common knowledge. Alice then chooses $p \in [0, 1]$ and Bob chooses $q \in [0, 1]$. The bits are drawn independently and each party measures with the preloaded instrument indexed by the received bit.

***Lemma 2:***

*In Scenario I,* $\Pi_B(p, q) = \frac{1}{\sqrt{2}}$ *for every* $(p, q) \in [0, 1]^2$.

*Proof:*

$\hat{V}(x, y) = \cos(\theta_y - \phi_x)$ gives

$\hat{V}(0, 0) = \cos\frac{\pi}{4} = \frac{1}{\sqrt{2}},$

$\hat{V}(1, 0) = \cos\left(\frac{\pi}{4} - \frac{\pi}{2}\right) = \frac{1}{\sqrt{2}},$

$\hat{V}(0, 1) = \cos\left(-\frac{\pi}{4}\right) = \frac{1}{\sqrt{2}},$

$\hat{V}(1, 1) = \cos\left(-\frac{\pi}{4} - \frac{\pi}{2}\right) = -\frac{1}{\sqrt{2}}.$

Hence, $\Pi_B = \frac{1}{\sqrt{2}}[(1 - q)(1 - p) + q(1 - p) + (1 - q)p + qp] = \frac{1}{\sqrt{2}} \ \forall (p, q) \in [0, 1]^2.$

Since neither player can influence the expected payoff through a unilateral change in the query probability, every $(p, q) \in [0, 1]^2$ constitutes a Nash equilibrium of Scenario I. ■

Thus, removing the referee, while leaving the cooperative instruments in place, does not touch Tsirelson’s number. Endogenous query laws are idle once $\left(V(0,0), V(0,1), V(1,0), V(1,1)\right) = (c, c, c, -c)$ with $c = \frac{1}{\sqrt{2}}$. No larger constant payoff is available i.e. that quadruple already saturates $V(0, 0) + V(1, 0) + V(0, 1) - V(1, 1) = 2\sqrt{2}$.

**Remark 1:**

The payoff $\Pi_B = (1 - q)(1 - p)V(0, 0) + q(1 - p)V(1, 0) + (1 - q)p\, V(0, 1) - qp\, V(1, 1)$ is independent of $(p, q)$ for every $(p, q) \in [0, 1]^2$ if and only if $\left(V(0,0), V(0,1), V(1,0), V(1.1)\right) = (c, c, c, -c)$ for some $c \in [-1,1]$. In that case $\Pi_B \equiv c$. Classically the local bound for a distribution-independent correlator of this sign pattern is $| c | \leq \frac{1}{2}$. On a quantum state the CHSH combination equals $4c$, and Tsirelson’s bound $4 | c | \leq 2\sqrt{2}$ forces $| c | \leq \frac{1}{\sqrt{2}}$. Lemma 2 is the case where $c = \frac{1}{\sqrt{2}}$ is produced by the cooperative instruments on $| \Phi^+ \rangle$. Endogenous queries change the payoff if and only if the four-tuple is *not* of this form.

*Scenario II: endogenous bases and endogenous signals*

*Stage 1:* Alice chooses $\phi = (\phi_0, \phi_1) \in T^2$ and Bob chooses $\theta = (\theta_0, \theta_1) \in T^2$ where

$T = R/\{2\pi n : n \in Z\}$. These choices are simultaneous.

*Stage 2:* The four correlators induced by $(\phi, \theta)$ are observed. Alice chooses $p \in [0, 1]$ and Bob chooses $q \in [0, 1]$.

***Lemma 3:***

*In Scenario II the mixed-strategy value is* $0$*. Every Nash equilibrium pays* $0$*.*

*Proof:*

Alice’s stage 1 and state 2 strategy sets are given by $(\phi_0, \phi_1)$ and $p$ respectively. And Bob’s strategy sets are is given by $(\theta_0, \theta_1)$ and $q$ respectively.

Let’s say if Alice plays the following strategy

$$(\phi_0, \phi_1) = (\phi, \phi + \pi).1_{\{c=0\}} + (\phi + \pi, \phi).1_{\{c=1\}} + (\phi, \phi)1_{\{c=2\}} + (\phi + \pi, \phi + \pi).1_{\{c=3\}} ,$$

where $P(c = 0) = P(c = 1) = P(c = 2) = P(c = 3) = \frac{1}{4}$ and $\phi \in (-\pi, \pi)$.

Fix any pure strategy of Bob: angles $(\theta_0, \theta_1)$ and an arbitrary continuation map from observed correlators to a number $q \in [0, 1]$.

Let $a = \cos(\theta_0 - \phi) \;\; and \;\; b = \cos(\theta_1 - \phi)$.

Also,

$$\cos(\theta_0 - \phi - \pi) = -\cos(\theta_0 - \phi) = -a$$

$$cos(\phi + \pi - \theta_0) = -cos(\theta_0 - \phi) = -a$$

$$\cos(\theta_1 - \phi - \pi) = -\cos(\theta_1 - \phi) = -b$$

$$cos(\phi + \pi - \theta_1) = -cos(\theta_1 - \phi) = -b$$

CASE – I: $(\phi_0, \phi_1) = (\phi, \phi)$

$$\left(\hat{V}(0,0), \hat{V}(1,0), \hat{V}(0,1), \hat{V}(1,1)\right)$$

$$= (\cos(\theta_0 - \phi), \cos(\theta_0 - \phi), \cos(\theta_1 - \phi), \cos(\theta_1 - \phi)) = (a, a, b, b)$$

$$\Pi_B(p, q) = (1 - q)(1 - p)\hat{V}(0,0) + q(1 - p)\hat{V}(1,0) + (1 - q)p\hat{V}(0,1) - qp\hat{V}(1,1).$$

i.e.

$$\Pi_B(p, q)$$

$$= (1 - q)(1 - p)a + q(1 - p)a + (1 - q)pb - qpb = (1 - p)a + p\big((1 - 2q)b\big).$$

If $b \geq 0$ and $p > 0$, $\Pi_B(p, q)$ is maximized at $q = 0$ and the maximum equals $\big((1 - p)a + pb\big)$.

If $b < 0$ and $p > 0$, $\Pi_B(p, q)$ is maximized at at $q = 1$ and the maximum equals $\big((1 - p)a - pb\big)$.

In either case, $\underset{q}{\max} \Pi_B = (1 - p)a + p\,|b|$.

Alice chooses $p$ to minimize $\underset{q}{\max} \Pi_B = (1 - p)a + p\,|b|$.

Clearly, $\underset{p}{\min}\, \underset{q}{\max}\, \Pi_B = \min\{a, |b|\} = \Pi_B^*$.

CASE – II: $(\phi_0, \phi_1) = (\phi + \pi, \phi + \pi)$

$$\left(\hat{V}(0,0), \hat{V}(1,0), \hat{V}(0,1), \hat{V}(1,1)\right)$$

$$= (-\cos(\theta_0 - \phi), -\cos(\theta_0 - \phi), -\cos(\theta_1 - \phi), -\cos(\theta_1 - \phi)) = (-a, -a, -b, -b)$$

$$\Pi_B(p, q) = (1 - q)(1 - p)\hat{V}(0,0) + q(1 - p)\hat{V}(1,0) + (1 - q)p\hat{V}(0,1) - qp\hat{V}(1,1).$$

i.e.

$$\Pi_B(p, q)$$

$$= (1 - q)(1 - p)(-a) + q(1 - p)(-a) + (1 - q)p(-b) - qp(-b)$$

$$= -(1 - p)a - p\left((1 - 2q)b\right).$$

If $b \geq 0$, $\Pi_B(p, q)$ is maximized at $q = 1$ and the maximum equals $-(1 - p)a + pb$.

If $b < 0$, $\Pi_B(p, q)$ is maximized at $q = 0$ and the maximum equals $-(1 - p)a - pb$.
In either case, $\max\limits_{q} \Pi_B = -(1 - p)a + p\,|b|$.

Alice chooses $p$ to minimize $\max\limits_{q} \Pi_B = -(1 - p)a + p\,|b|$.

Clearly, $\min\limits_{p} \max\limits_{q} \Pi_B = \min\{-a, |b|\} = \Pi_B^*$.

CASE – III: $(\phi_0, \phi_1) = (\phi, \phi + \pi)$

$$\left(\hat{V}(0,0), \hat{V}(1,0), \hat{V}(0,1), \hat{V}(1,1)\right)$$

$$= (\cos(\theta_0 - \phi), -\cos(\theta_0 - \phi), \cos(\theta_1 - \phi), -\cos(\theta_1 - \phi)) = (a, -a, b, -b)$$

$$\Pi_B(p, q) = (1 - q)(1 - p)\hat{V}(0,0) + q(1 - p)\hat{V}(1,0) + (1 - q)p\hat{V}(0,1) - qp\hat{V}(1,1).$$

i.e.

$$\Pi_B(p, q)$$

$$= (1 - q)(1 - p)(a) + q(1 - p)(-a) + (1 - q)p(b) - qp(-b)$$

$$= (1 - 2q)(1 - p)a + pb.$$

If $a \geq 0$, $\Pi_B(p, q)$ is maximized at $q = 0$ and the maximum equals $(1 - p)a + pb$.

If $a < 0$, $\Pi_B(p, q)$ is maximized at $q = 1$ and the maximum equals $-(1 - p)a + pb$.
In either case, $\max\limits_{q} \Pi_B = (1 - p)|a| + pb$.

Alice chooses $p$ to minimize $\max\limits_{q} \Pi_B = (1 - p)|a| + pb$.

Clearly, $\min\limits_{p} \max\limits_{q} \Pi_B = \min\{|a|, b\} = \Pi_B^*$.

CASE – IV: $(\phi_0, \phi_1) = (\phi + \pi, \phi)$

$$\left(\hat{V}(0,0),\hat{V}(1,0),\hat{V}(0,1),\hat{V}(1,1)\right)$$

$$= (-\cos(\theta_0 - \phi), \cos(\theta_0 - \phi), -\cos(\theta_1 - \phi), \cos(\theta_1 - \phi)) = (-a, a, -b, b)$$

$$\Pi_B(p,q) = (1-q)(1-p)\hat{V}(0,0) + q(1-p)\hat{V}(1,0) + (1-q)p\hat{V}(0,1) - qp\hat{V}(1,1).$$

i.e.

$$\Pi_B(p,q)$$

$$= (1-q)(1-p)(-a) + q(1-p)(a) + (1-q)p(-b) - qp(b)$$

$$= -(1-2q)(1-p)a - pb.$$

If $a \geq 0$, $\Pi_B(p,q)$ is maximized at $q = 1$ and the maximum equals $(1-p)a - pb$.

If $a < 0$, $\Pi_B(p,q)$ is maximized at $q = 0$ and the maximum equals $-(1-p)a - pb$.

In either case, $\underset{q}{\max}\Pi_B = (1-p)|a| - pb$.

Alice chooses $p$ to minimize $\underset{q}{\max}\Pi_B = (1-p)|a| - pb$.

Clearly, $\underset{p}{\min}\,\underset{q}{\max}\,\Pi_B = \min\{|a|, -b\} = \Pi_B^*$.

Since,

$$(\phi_0, \phi_1) = (\phi, \phi+\pi).1_{\{c=0\}} + (\phi+\pi, \phi).1_{\{c=1\}} + (\phi,\phi)1_{\{c=2\}} + (\phi+\pi, \phi+\pi).1_{\{c=3\}},$$

where $P(c=0) = P(c=1) = P(c=2) = P(c=3) = \frac{1}{4}$ and $\phi \in (-\pi, \pi)$,

therefore, $E(\Pi_B^*) = \frac{1}{4}(\min\{a,|b|\} + \min\{-a,|b|\} + \min\{b,|a|\} + \min\{-b,|a|\})$

Let $S = \min\{a,|b|\} + \min\{-a,|b|\} + \min\{b,|a|\} + \min\{-b,|a|\}$.

Since, $\min\{z, t\} + \min\{-\mathrm{z}, \mathrm{t}\} = -(|z| - t)_+$ if $t \geq 0$

Hence,

$\min\{a, |b|\} + \min\{-a, |b|\} = -(|a| - |b|)_+$ and

$$\min\{b, |a|\} + \min\{-b, |a|\} = -(|b| - |a|)_+$$

Therefore, $S = -(|a| - |b|)_+ - (|b| - |a|)_+$.

For any real number $r$, one has $r_+ + (-r)_+ = |r|$, and thus

$$(|a| - |b|)_+ + (|b| - |a|)_+ = ||a| - |b||$$

Therefore, $S = -||a| - |b|| \leq 0$. Thus, $E(\Pi_B^*) = \frac{S}{4} \leq 0$.

This implies that Alice has a strategy that pays her a guarantee of $0$, irrespective of what Bob’s strategy is.

Proceeding similarly, let’s say if Bob plays the following strategy

$$(\theta_0, \theta_1) = (\theta, \theta).1_{\{k=0\}} + (\theta + \pi, \theta).1_{\{k=1\}} + (\theta, \theta + \pi).1_{\{k=2\}} + (\theta + \pi, \theta + \pi).1_{\{k=3\}} \, ,$$

where $P(k = 0) = P(k = 1) = P(k = 2) = P(k = 3) = \frac{1}{4}$ and $\theta \in (-\pi, \pi)$.

Proceeding similarly, $E(\Pi_B^*) \geq 0$.

Thus, in the Nash equilibrium, $E(\Pi_B^*) = 0$ necessarily. ■

**Lemma 4:**

*In every Nash equilibrium of Scenario II, neither player employs a deterministic first-stage measurement profile.*

*Proof:*

For any pure $\phi = (\phi_0, \phi_1)$ chosen by Alice, allows Bob to set $\theta_0 = \theta_1 = \phi_0$ and then $q = 0$, securing $\Pi_B = (1 - p)\cos(\theta_0 - \phi_0) + p\cos(\theta_1 - \phi_0) = 1$ irrespective of Alice's continuation strategy. This contradicts Lemma 3.

Symmetrically, for any pure $\theta = (\theta_0, \theta_1)$ chosen by Bob, allows Alice to choose $\phi_0 = \phi_1 = \theta_0 + \pi$ and subsequently $p = 0$. Consequently $\Pi_B = -1$ irrespective of Bob's continuation strategy. This again contradicts Lemma 3. ■

***Lemma 5:***

*In every mixed-strategy Nash equilibrium of Scenario II, Alice’s two measurement angles satisfy* $\phi_1 - \phi_0 \in \{0, \pi\} \ (mod\ 2\pi)$ *almost surely, and likewise* $\theta_1 - \theta_0 \in \{0, \pi\} \ (mod\ 2\pi)$ *for Bob. Consequently, both players employ compatible local observables almost surely, and the equilibrium correlations satisfy the classical CHSH inequality.*

*Proof:*

Let $\mu_A^*$ be Alice’s equilibrium distribution over angle pairs. Suppose, for contradiction, that $\mu_A^*$ assigns positive probability to a set of profiles on which $\phi_1 - \phi_0 \notin \{0, \pi\}$.

Bob may deviate to the four-point security strategy of Lemma 3, using an arbitrary reference angle $\beta$, and thereafter play an optimal continuation. The expected payoff of this deviation is bounded below by $\frac{1}{4} \int | \cos | \ | (\beta - \phi_0) | - | \cos(\beta - \phi_1) \, d\mu_A^*(\phi). |$.

The integrand is nonnegative. By Lemma 3 the value of the game is zero, so Bob cannot obtain a strictly positive payoff. The integral must therefore vanish for every $\beta$ i.e

$|\cos(\beta - \phi_0)| = |\cos(\beta - \phi_1)|$ for all $\beta$ $\mu_A^*$ almost surely.

Choosing first $\beta = 0$ and then $\beta = \frac{\pi}{4}$ yields, almost surely with respect to $\mu_A^*$,

$|\cos\phi_0| = |\cos\phi_1|$ and $\left|\cos\left(\frac{\pi}{4} - \phi_0\right)\right| = \left|\cos\left(\frac{\pi}{4} - \phi_1\right)\right|$

Squaring the first identity gives $\cos(2\phi_0) = \cos(2\phi_1)$.

Squaring the second identity gives $\sin(2\phi_0) = \sin(2\phi_1)$.

Hence $2\phi_0 \equiv 2\phi_1 \pmod{2\pi}$,
which is equivalent to $\phi_1 - \phi_0 \in \{0, \pi\} \pmod{2\pi}$.

This contradicts the supposition that $\mu_A^*$ charges a set of incompatible profiles. The symmetric argument, with the roles of the two players reversed, shows that Bob’s equilibrium distribution is likewise supported only on compatible pairs. ■

**Corollary 1.**
*In every mixed-strategy Nash equilibrium of Scenario II the four correlators of the realized measurement profile satisfy the classical CHSH inequality almost surely, even though the players share a maximally entangled state.*

*Proof:*
By Lemma 5 there is a probability-one set of equilibrium profiles on which

$\phi_1 - \phi_0 \in \{0, \pi\} \pmod{2\pi}$ and $\theta_1 - \theta_0 \in \{0, \pi\} \pmod{2\pi}$.

On this set the correlator formula $\hat{V}(x, y) = \cos(\theta_y - \phi_x)$ immediately implies that shifting an angle by $\pi$ multiplies every correlator involving that measurement by $-1$. Consequently, there exist signs $s_A, s_B \in \{-, 11\}$ such that

$\hat{V}(1, 0) = s_A\, \hat{V}(0, 0)$,
$\hat{V}(0, 1) = s_B\, \hat{V}(0, 0)$,
$\hat{V}(1, 1) = s_A s_B\, \hat{V}(0, 0)$.

(The sign $s_A = -1$ precisely when $\phi_1 = \phi_0 + \pi$, and likewise for $s_B$.)

Let $z = \hat{V}(0, 0)$. The CHSH combination on the profile is then

$$S = \hat{V}(0, 0) + \hat{V}(1, 0) + \hat{V}(0, 1) - \hat{V}(1, 1) = z(1 + s_A + s_B - s_A s_B)$$

The factor in parentheses equals $2$ if $s_A = 1$ and equals $2s_B$ if $s_A = -1$.

Thus, almost surely $|S| \leq 2|z| \leq 2$, since $|z| \leq 1$.

This is the classical CHSH bound. ■

**Remark:** The observability of the correlators is crucial to the equilibrium restriction in Lemma 5. Although a global output relabelling reverses the sign of every correlator, the players can condition their subsequent query choices on the realized correlator profile. Consequently, randomizing between an arbitrary incompatible measurement profile and its global output complement need not constitute a security strategy. The four-point deviations in Lemma 3 exploit precisely this dependence of continuation play on observed measurement consequences.

*Comparison*

Scenario I keeps the designer of the instruments and drops only the referee’s query lottery. The quantum number survives: $\Pi_B \equiv \frac{1}{\sqrt{2}}$. Scenario II also lets each lab choose its own instruments. The zero-sum value collapses to $0$, the value of the classical game of Section 3. The two operations — endogenizing signals and endogenizing bases — are not interchangeable. Tsirelson is attached to coordinated instruments, not to the mere presence of $|\ \Phi^+\rangle$.

## **4. Concluding remarks**:

The CHSH protocol assigns two tasks to a referee: it draws the query bits, and it commits both laboratories to a matched four-tuple of instruments. The two tasks are separable. This note treats them separately, on the single state $|\ \Phi^+\rangle$, with zero-sum payoffs.

If only the query laws are strategic and the cooperative Tsirelson instruments remain in place, then $\hat{V}(0, 0) = \hat{V}(1, 0) = \hat{V}(0, 1) = -\hat{V}(1, 1) = \frac{1}{\sqrt{2}}$.
So, $\Pi_B = 1/\sqrt{2}$ for every $(p, q)$(Lemma 2). Removing the referee’s lottery does not remove the bound. If each laboratory also chooses its own instruments, a local relabelling of outputs flips the sign of every $\hat{V}(x, y)$. Mixing a measurement map with that relabelling holds the opponent at zero; both players have such a mix; every Nash equilibrium therefore pays zero, as in the classical game of Section 2 (Lemma 3). The Bell pair is still available. Equilibrium play does not use it.

The three numbers that matter are the cooperative Tsirelson value, the value of Scenario I, and the Nash value of Scenario II: $\left(\frac{1}{\sqrt{2}},\ \frac{1}{\sqrt{2}},\ 0\right)$.
Tsirelson’s number is the value of coordinated instruments on an entangled state. It is not the equilibrium value of a zero-sum game in which each laboratory selects its own bases. Device-independent protocols and XOR-game analyses that invoke CHSH already assume the coordination step — a referee, a designer, or a recommended measurement [Acín et al. 2007; Cleve et al. 2004]. The present note does not contest those models. It isolates the assumption they rely on. Lemma 2 states that the assumption is robust to adversarial query frequencies. Lemma 3 states that the assumption is not optional: without it the quantum advantage does not survive as Nash play.

Two limitations belong with the claim. The analysis uses planar real measurements on $|\Phi^+\rangle$. The other Bell states are local-Pauli images of $\Phi^+$ and do not change the two quantum numbers. General POVMs and higher-dimensional strategies cannot raise the cooperative value above Tsirelson and do not remove the output-relabelling mix of Scenario II; a complete classification is left open. The paper also does not compute a resource curve for partial alignment or one-sided commitment of a device. Those are the natural next questions: how much classical coordination is required to restore a positive zero-sum value, and for which XOR games the zero-sum value equals the classical value.

Until those questions are answered, the correct sentence is the short one. Endogenous queries do not destroy Tsirelson. Endogenous bases do.